\documentclass[11pt]{article}

\usepackage[a4paper,margin=2.4cm]{geometry}
\usepackage[T1]{fontenc}
\usepackage[utf8]{inputenc}
\usepackage{lmodern}
\usepackage{amsmath,amssymb}
\usepackage{graphicx}
\usepackage{booktabs}
\usepackage{tabularx}
\usepackage[font=small,labelfont=bf]{caption}
\usepackage[numbers,sort&compress]{natbib}
\usepackage{xcolor}
\usepackage{microtype}
\usepackage{listings}
\usepackage[section]{placeins}
\usepackage[colorlinks=true,linkcolor=blue!50!black,citecolor=blue!50!black,urlcolor=blue!50!black]{hyperref}

\graphicspath{{figures/}}
\newcommand{\sigq}{\sigma''}
\newcommand{\dsigq}{\Delta\sigma''}

\title{A cloud-based scientific agentic system for geophysics analysis}

\author{Chao Zeng\\[2pt]\small Pacific Northwest National Laboratory, Richland, WA, USA\\\small \href{mailto:chao.zeng@pnnl.gov}{chao.zeng@pnnl.gov}}
\date{}

\begin{document}
\maketitle

\begin{abstract}
Interpreting a spectral induced polarization (SIP) experiment chains many computations---spectral quality checks, relaxation fits, pore-fluid chemistry, transport and pore-scale models---that are usually run by hand, with defaults and exclusions that go unrecorded. Large-language-model (LLM) agents could carry out such chains, but they produce plausible numbers that nobody computed, and they are usually judged by how convincing their answers read. We describe a deployed cloud agent for SIP laboratory data built on one rule: the language model plans, calls tools and explains, and every number comes from a tool. The system has a web frontend; event-driven ingest that keeps raw data immutable and records provenance; a curated Parquet store; a ReAct agent on Claude Sonnet~5.5 in Amazon Bedrock with a code sandbox; and three separately deployed tool services---characterization (18 tools), mechanistic modeling (33 tools, including PHREEQC and OpenPNM) and literature retrieval over 1,652 documents---behind schema-validated contracts; and a self-hosted Langfuse stack that traces every model and tool call. ``Undetermined'' is an allowed answer, and data exclusions are logged, never silent. We verify the system with 583 unit and contract tests, 131 mutation tests that each remove one guardrail, a synthetic column with known truth, and live regression on the deployed agent. We then validate it as one would a model: on open data, against an independent published model, with data held out. For the ZnBr$_2$ injection of Strobel et al.\ (2025) the model built from the agent's tools reproduces the measured imaginary-conductivity change spectra over 0.1--50~Hz with a root-mean-square error of 0.076, 0.086 and 0.117~$\mu$S\,cm$^{-1}$ for the three electrode pairs, against 0.213, 0.236 and 0.149 for the published model; the error is the same on frequencies left out of the fit, and the agent's model is better in a flush window it never saw. The lesson is that scientific agents should be held to the standard of scientific models: measured data, an independent reference, and held-out evidence.
\end{abstract}


\section{Introduction}
\label{sec:intro}

Interpreting a laboratory geophysical experiment is rarely one calculation. In spectral induced polarization (SIP), the complex conductivity $\sigma^* = \sigma' + i\sigq$ of a sample is measured over several decades of frequency, often hundreds of times while a solution flows through a column~\citep{kemna2012}. Turning such a record into a statement about the pore space---whether a mineral precipitated, whether ions sorbed, or whether only the pore water changed---requires a chain of steps: checking each spectrum for causal consistency~\citep{boukamp1995}; fitting relaxation models~\citep{colecole1941,pelton1978}; estimating the pore fluid and its conductivity, which confounds every surface signal~\citep{weller2013}; running geochemical speciation~\citep{parkhurst2013} and transport; and relating relaxation times to pore sizes~\citep{schwarz1962,revil2010}. Each step has choices: which frequencies to trust, how many relaxation terms to fit, which reference state to subtract. In practice those choices are made by hand, and the record of them is incomplete.

Large-language-model (LLM) agents that plan and call tools~\citep{yao2023react,schick2023toolformer} could run such chains, and agents for chemistry and laboratory automation have shown the potential~\citep{bran2024chemcrow,boiko2023coscientist,wang2023discovery}. Their failure modes are as well known as their promise. They produce numbers no tool computed~\citep{ji2023hallucination}. They apply defaults silently. Their reasoning cannot be checked step by step. And they are usually evaluated on whether their answers look right to a reader, not on whether the results match data.

This paper describes a deployed agent for SIP laboratory data designed around these failure modes, and it validates the agent the way one would validate a scientific model. The design rests on three positions. First, the language model plans, selects tools and explains, but every number in an answer is the output of a typed, deterministic tool or a value in the input data. Second, each scientific capability is a small, separately deployed service behind a schema-validated contract, so that it can be tested on its own, including against inputs that should make it refuse. Third, the system may answer ``undetermined'': a relaxation time that the data do not resolve, an effect within its error bar, or a verdict that changes under plausible variations of the input is reported as such rather than smoothed over.

Design principles are necessary but not sufficient. An agent that answers questions about measured data is, in effect, a model of those data, and it should be judged as one: on measured data, against an independent reference, with data held out of anything it was fitted to. We therefore test the system against an open SIP column experiment and its published reactive-transport interpretation~\citep{strobel2025,strobel2024data}, using the published model only as an independent verifier.

The paper makes four contributions. It describes a deployed cloud architecture for agentic analysis of geophysical laboratory data, comprising a web frontend, event-driven ingest that keeps raw data immutable and records provenance, a curated store, a ReAct agent with a code sandbox, three tool services (characterization, modeling and literature) behind Model Context Protocol (MCP) contracts~\citep{mcp2024}, and self-hosted observability that records every model and tool call. It sets out a guardrail design in which the model never produces a number, tool inputs and outputs are schema-validated, ``undetermined'' is a valid answer and data exclusions are recorded. It proposes a verification method for such a system that combines unit and contract tests, mutation tests that each remove one guardrail, a synthetic column with known truth and live regression on the deployed agent. Finally, it validates the system on open data against an independent published model, with held-out frequencies, a held-out time window and transfer to other experiments on the same column.

Section~\ref{sec:background} gives background. Section~\ref{sec:system} describes the system and Section~\ref{sec:verification} its verification. Section~\ref{sec:case} presents the case study. Section~\ref{sec:discussion} discusses what made the agent trustworthy, the limitations, and how the design generalizes.

\section{Background}
\label{sec:background}

\subsection{SIP in reacting porous media}

SIP measures the frequency dependence of the complex conductivity of a rock or soil, typically between millihertz and kilohertz~\citep{kemna2012}. The in-phase part $\sigma'$ is dominated by conduction through the pore fluid, scaled by the formation factor $F$~\citep{archie1942}, plus surface conduction. The quadrature part $\sigq$ arises from polarization of the electrical double layer at grain and pore surfaces and is therefore sensitive to surface area, surface chemistry and pore geometry~\citep{weller2013}. Relaxation models---Debye, Cole--Cole~\citep{colecole1941}, Pelton~\citep{pelton1978}---or distributions of relaxation times describe the spectral shape; in membrane and grain-polarization models a relaxation time $\tau$ relates to a length scale $r$ through $\tau = r^2/(2D)$, with $D$ an effective ionic diffusion coefficient~\citep{schwarz1962,revil2010}.

Because $\sigq$ responds to the surface \emph{and} to the pore water, SIP has been proposed for monitoring sorption, precipitation and redox processes. The fluid is the main confounder: a change in salinity changes surface conductance and relaxation times even when the solid is unchanged~\citep{weller2013}. Strobel et al.~\citep{strobel2025} tested the approach critically. They injected NaBr, CaBr$_2$ and ZnBr$_2$ through sand columns, measured SIP at three electrode pairs and outflow chemistry, and interpreted the data with a Bayesian reactive-transport model with cation exchange, coupled to the SIP signal at 1~Hz by a linear relation between the change in $\sigq$, the tracer concentration and the sorbed Zn. Their data, code and posterior samples are openly available~\citep{strobel2024data}. Ben Moshe et al.~\citep{benmoshe2021} followed ion exchange fronts with SIP in a similar setting.

\subsection{LLM agents for science}

Tool-augmented LLM agents interleave reasoning with calls to external functions~\citep{yao2023react,schick2023toolformer}. In chemistry they plan syntheses with domain tools~\citep{bran2024chemcrow} and drive laboratory hardware~\citep{boiko2023coscientist}. Protocols such as MCP standardize how an agent discovers and calls tools~\citep{mcp2024}. Evaluations of such agents mostly score task completion or expert judgement of the answers. Agents for geophysical data, where the main risk is a fabricated or silently biased number rather than a failed task, have received little attention, and we are not aware of one that has been validated against an independent mechanistic model on open data.

\subsection{Provenance}

Reproducible analysis needs immutable raw data, recorded transformations and machine-readable metadata~\citep{wilkinson2016fair}. In an agentic system provenance must cover one more layer: which tool produced which number in which answer, with which inputs.

\section{System design}
\label{sec:system}

\subsection{Design principles}

Each principle is enforced by a mechanism rather than by instructions to the model. Numerical results come only from tool outputs or input data: the system prompt forbids invented values, and the live regression checks the tool inputs and outputs behind real answers (Section~\ref{sec:verification}). Every answer keeps observations, model results and interpretations apart, and literature claims carry citations from retrieved sources. Failures are loud: tools raise explicit errors on missing columns or invalid inputs, fits that reach a parameter bound or leave a parameter unresolved return flags, and the agent reports refusals to the user. Raw data are immutable and their provenance is recorded, and every exclusion of data, such as a frequency band or a sweep, is recorded as a quality-control (QC) flag. The tools themselves are small, deterministic and single-purpose, and none calls an LLM. Finally, schema-validated contracts (Pydantic) govern every boundary between the agent, the services and the store.

\subsection{Deployed architecture}

\begin{figure}[!htbp]
\centering
\includegraphics[width=\textwidth]{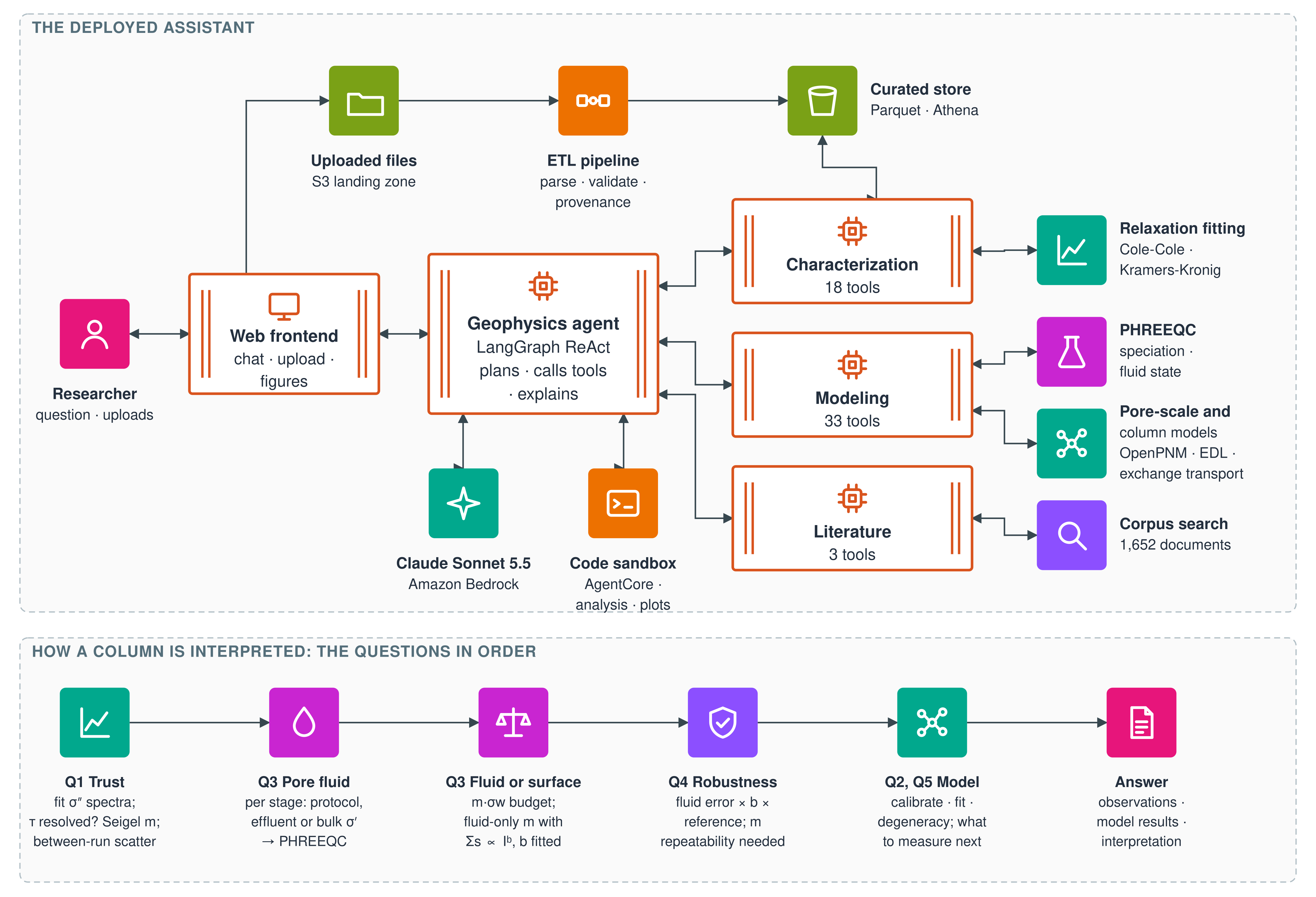}
\caption{The deployed assistant (top) and the order in which it interprets a column (bottom). Every number comes from a tool; the language model plans, calls tools and explains. Colours follow the AWS service categories. At any step the answer may be ``undetermined''---an unresolved $\tau$, a chargeability within $2\sigma$ of zero, or a verdict that holds in fewer than 90\% of input variations---and is reported as such. Literature retrieval supplies the protocol behind step~2 and the citations in the answer; it never supplies a number.}
\label{fig:system}
\end{figure}

Figure~\ref{fig:system} (top) shows the deployment on Amazon Web Services; Table~\ref{tab:components} lists the components. A researcher works in a web frontend (Streamlit) that offers chat, upload and figure display. Uploads land in an S3 landing zone; an event-driven ETL pipeline parses, validates and records provenance, and writes analysis-ready Parquet tables queried with Athena. The agent is a LangGraph~\citep{langgraph} ReAct loop on Claude Sonnet~5.5 served by Amazon Bedrock. It plans, calls tools and explains; a code sandbox (Bedrock AgentCore) runs analysis and plotting code on tool outputs.

Three tool services run as separate containers behind MCP: \emph{characterization} (18 tools), \emph{modeling} (33 tools) and \emph{literature} (3 tools). Each wraps its engines: relaxation fitting and Kramers--Kronig tests; PHREEQC~\citep{parkhurst2013}; pore-network models in OpenPNM~\citep{gostick2016}, electrical double-layer physics and exchange transport; and hybrid search over a corpus of 1,652 documents in OpenSearch Serverless. Separate services isolate heavy and conflicting dependencies, can be sized and scaled independently, are tested independently, and can be replaced without touching the agent. All calls carry timeouts and retries have hard limits.

The fourth capability is not a tool but a record. A self-hosted Langfuse~\citep{langfuse} stack, deployed with its own infrastructure code on the same container platform (web and worker services, ClickHouse for traces, Postgres for metadata, Redis for queues), receives a trace for every conversation turn. Each trace holds the model generations with their token counts and latency, and each tool call with its inputs, outputs and duration, grouped by conversation and tagged with the response depth. The traces serve three purposes: they are the provenance of every number in an answer, since each number can be followed back to the tool call that returned it; they are the material of the live regression (Section~\ref{sec:verification}); and they give the cost and latency of the system (Section~\ref{sec:discussion}). Self-hosting keeps prompts, data and answers inside the project's cloud account.

\begin{table}[!htbp]
\centering
\small
\caption{System components.}
\label{tab:components}
\begin{tabularx}{\textwidth}{@{}l>{\raggedright\arraybackslash}p{0.27\textwidth}>{\raggedright\arraybackslash}X@{}}
\toprule
Layer & Component & Responsibility \\
\midrule
Interface & Web frontend (Streamlit) & Chat, upload with metadata capture, figures, response depth \\
Ingest & S3 landing zone, ETL pipeline & Parse, validate, content-hash deduplication, provenance sidecars \\
Store & Parquet on S3, Athena & Curated, analysis-ready series, runs and sweeps \\
Agent & LangGraph ReAct on Claude Sonnet 5.5 (Bedrock) & Planning, tool selection, explanation; bounded iterations \\
Sandbox & Bedrock AgentCore & Code execution and plotting on tool outputs \\
Services & Characterization (18 tools) & QC, Kramers--Kronig, Cole--Cole/Pelton fits, $\sigq$ fits, features, repeatability \\
 & Modeling (33 tools) & PHREEQC, fluid from bulk conductivity, cation-exchange transport, SIP calibration and prediction, OpenPNM, robustness, design \\
 & Literature (3 tools) & Keyword, neural and hybrid search with citable chunks \\
Observability & Langfuse (self-hosted: web, worker, ClickHouse, Postgres, Redis) & Per-conversation traces of model and tool calls: inputs, outputs, tokens, latency, cost \\
\bottomrule
\end{tabularx}
\end{table}

\subsection{Data path and provenance}

At upload the frontend captures metadata the files do not carry: the measurement date, column and condition (parsed from a file-naming rule when present, entered by hand otherwise), the geometric factor $k$ of the cell (with $\rho = kR$), instrument, operator and free-text provenance (Fig.~\ref{fig:ui}b). Ingest is idempotent: a file whose content hash is already in the store is not ingested again, and the user is told which existing series it matches. Fields inferred rather than read are marked as inferred. Raw files are never modified; each run has a sidecar with its geometric factor and timestamps.

\subsection{The agent loop and the interpretation sequence}

The agent follows an interpretation sequence (Fig.~\ref{fig:system}, bottom) rather than a fixed pipeline: (Q1) which observables can be trusted---spectra checked, $\sigq$ fitted, $\tau$ resolved or not, and the scatter between repeated runs; (Q3) which pore water each stage saw, from the protocol, effluent analyses or bulk conductivity through PHREEQC; whether the change is in the fluid or the surface; (Q4) whether the verdict survives what was not measured (fluid error, the salinity scaling of surface conductance, the choice of reference); (Q2, Q5) what a model calibrated on the data implies, which parameters the data determine, and what to measure next. The answer separates observations, model results and interpretation and states the conditions under which it holds. Iterations are bounded; when a tool refuses (for example because a required fluid state is missing) the refusal and its consequence for the answer are reported.

\subsection{Tool services}

\begin{figure}[!htbp]
\centering
\includegraphics[width=0.72\textwidth]{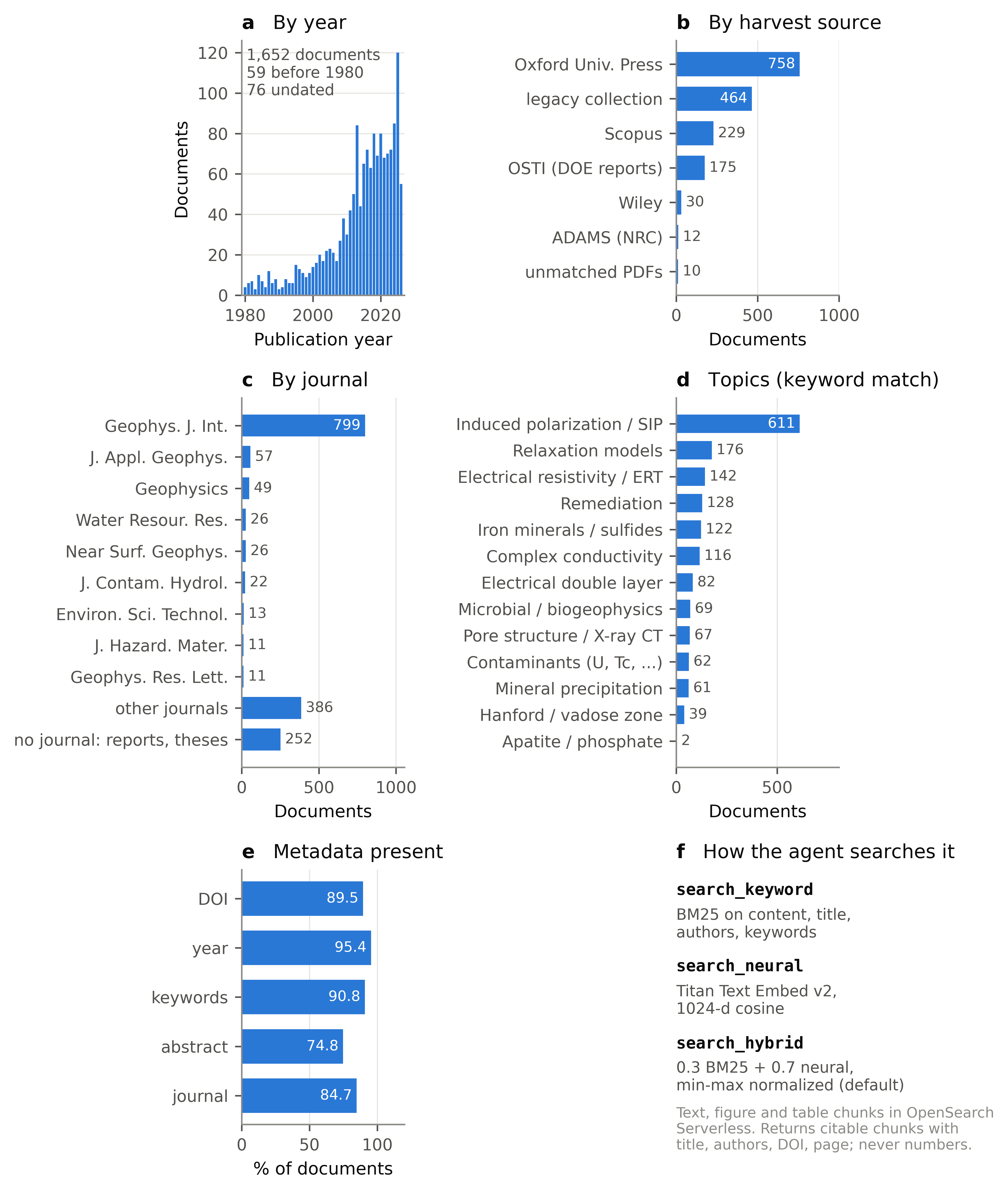}
\caption{The literature corpus behind the literature service: documents by publication year (a), harvest source (b), journal (c) and topic by keyword match (d); share of documents with each metadata field (e); and the three search tools (f).}
\label{fig:corpus}
\end{figure}

The corpus holds 1,652 documents on SIP, complex conductivity, remediation and related topics (Fig.~\ref{fig:corpus}). Three tools search it: BM25 keyword search, neural search with 1024-dimensional Titan text embeddings, and a hybrid ($0.3\times$BM25 $+$ $0.7\times$neural, min--max normalized). Results are citable chunks of text, figures and tables with title, authors, DOI and page. Retrieval never supplies a number to an answer.

\begin{figure}[!htbp]
\centering
\includegraphics[width=\textwidth]{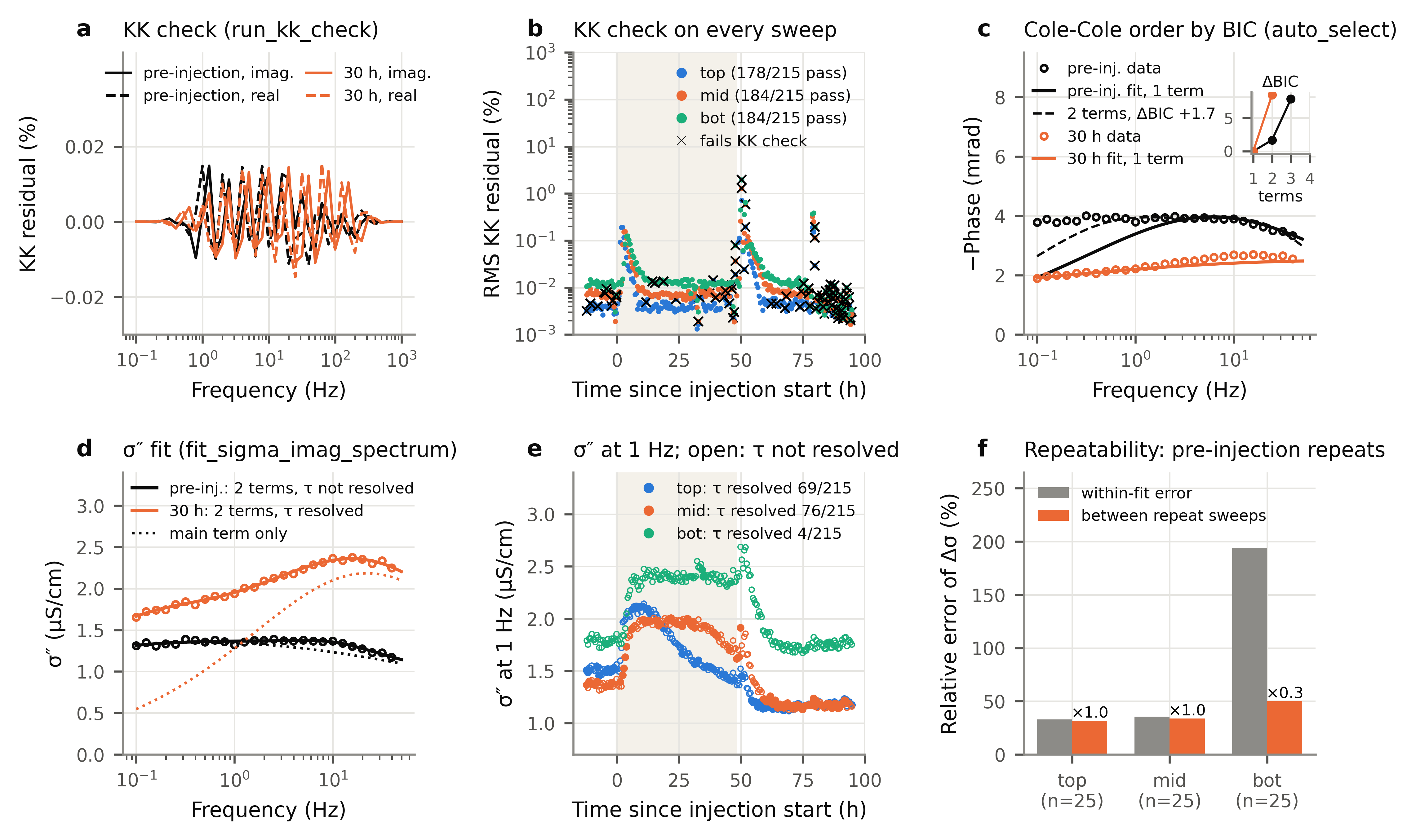}
\caption{The characterization service on the case-study data (ZnBr$_2$, column OM01; tools as deployed, store read replaced by the file read). (a) Kramers--Kronig residuals of a pre-injection and a 30~h sweep. (b) The check on all 645 sweeps; $\times$ marks sweeps that fail. (c) Cole--Cole phase fits with the number of terms selected by BIC; inset: $\Delta$BIC against number of terms. (d) $\sigq$ fits with one or two terms and whether $\tau$ is resolved; dotted: main term only. (e) $\sigq$ at 1~Hz through time; open symbols where $\tau$ is not resolved. (f) Within-fit error against the scatter of repeated pre-injection sweeps.}
\label{fig:char}
\end{figure}

Figure~\ref{fig:char} shows the characterization tools on the case-study data. A linear Kramers--Kronig test~\citep{boukamp1995} checks every sweep before anything is fitted (Fig.~\ref{fig:char}a,b). Cole--Cole models are fitted with the number of terms selected by the Bayesian information criterion and the runner-up reported when close (c). The $\sigq$ spectrum is fitted with one or two terms, and the tool reports whether $\tau$ is resolved, that is, whether its peak lies inside the measured band with a bounded error (d, e). Repeatability is computed from repeated sweeps and compared with the within-fit error (f): for the bottom pair of the case study, the within-fit error of the change is about four times the between-sweep scatter, so fitting errors alone would misstate what the data can resolve.

\begin{figure}[!htbp]
\centering
\includegraphics[width=\textwidth]{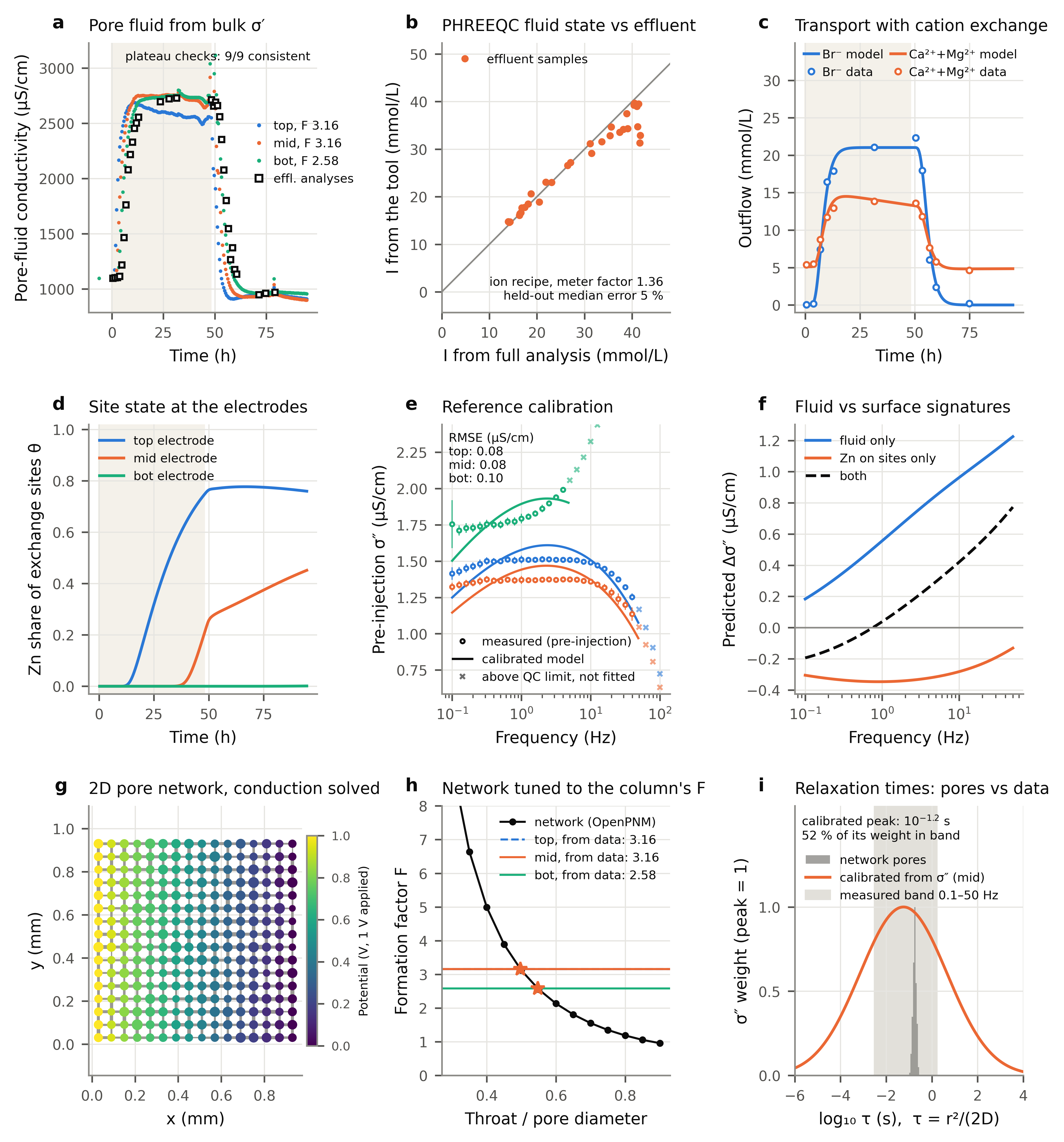}
\caption{The modeling service on the case-study data, with transport and coupling parameters from the final fit. (a) Pore-fluid conductivity from bulk conductivity per sweep and pair against effluent conductivity computed with PHREEQC from the ion analyses; 9 of 9 plateau checks consistent. (b) Ionic strength from the fluid-state tool against the full analyses (meter factor 1.36 from four pre-injection samples; held-out median error 5\%). (c) Outflow Br$^-$ and Ca$^{2+}$+Mg$^{2+}$ from the cation-exchange transport model. (d) Zn share of the exchange sites at the three electrodes. (e) Pre-injection $\sigq$ with the calibrated relaxation-time distribution; $\times$: above the QC limit, logged and not fitted. (f) Predicted change spectrum for a fluid change alone, Zn on the sites alone, and both. (g) A 2D OpenPNM network with the solved potential. (h) Network formation factor against throat-to-pore diameter ratio, tuned to each pair's apparent $F$. (i) Relaxation times of the network pores against the distribution calibrated from $\sigq$, both weighted by their $\sigq$ contribution; the network pore size is illustrative.}
\label{fig:model}
\end{figure}

The modeling tools (Fig.~\ref{fig:model}) cover geochemistry, forward models, calibration, pore fluid, fluid-versus-surface attribution, robustness, inversion and experimental design, and the coupling between column transport and SIP. Pore-fluid conductivity is estimated from bulk conductivity per sweep with a formation factor checked against effluent analyses (a); PHREEQC converts conductivity to an ionic strength using an ion recipe (b). A one-dimensional advection--dispersion model with cation exchange simulates the column (c) and hands the exchange-site state at each electrode (d) to the SIP model. The SIP model is a distribution of Debye relaxations over pore radii, $\tau = r^2/(2D)$, calibrated on a measured reference spectrum (e), and predicts the change spectrum for a given change in fluid and sites; fluid and surface changes leave different spectral signatures (f). A pore-network tool (OpenPNM) solves conduction on a network and tunes it to the measured formation factor (g, h), and relates network pore sizes to the calibrated relaxation-time distribution (i).

\subsection{Interface and an example answer}

\begin{figure}[!htbp]
\centering
\includegraphics[width=\textwidth]{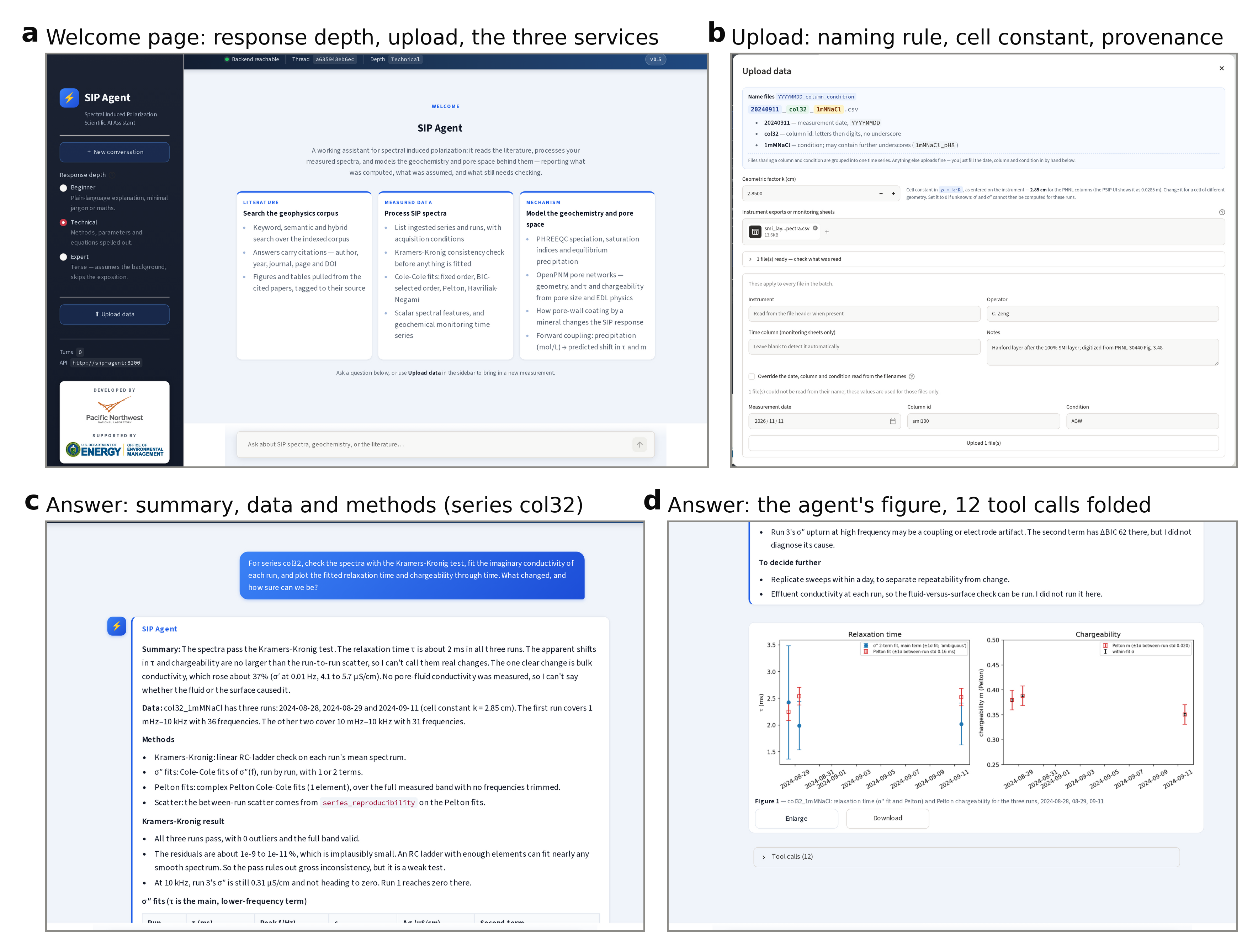}
\caption{The web frontend. (a) Welcome page: response depth, upload and the three services. (b) Upload form: file-naming rule, geometric factor and provenance fields. (c, d) One answer from the live deployment to a request to check, fit and plot a stored series: summary, data and methods (c), and the figure the agent produced from tool outputs, with its 12 tool calls folded (d). Captured on 15 December 2026.}
\label{fig:ui}
\end{figure}

Figure~\ref{fig:ui} shows the interface: the welcome page with the choice of response depth (a), the upload form (b), and an answer from the live deployment (c, d). Asked to check the spectra of a stored series with the Kramers--Kronig test, fit $\sigq$ per run and plot the relaxation time and chargeability through time, the agent made 12 tool calls and answered in about 90~s. It reports that all three runs pass the test but calls the pass a weak check; that $\tau \approx 2$~ms in all runs; and that the apparent shifts in $\tau$ and chargeability are no larger than the run-to-run scatter, which it measured as 8.7 times the within-fit error, so it does not call them changes. It identifies the one clear change, a 37\% rise in bulk conductivity, and states that without pore-fluid data it cannot say whether fluid or surface caused it. It draws the figure from tool outputs and lists what would decide the question: replicate sweeps within a day and effluent conductivity at each run.

\subsection{Implementation}
\label{sec:implementation}

Every tool has a typed contract. Inputs and outputs are Pydantic models: the input schema is published to the model through MCP, and the output is returned as structured JSON in which the conditions for using a number are fields next to it. Listing~\ref{lst:schema} shows part of the output of the $\sigq$ spectrum fit. The relaxation time is returned together with the flags that decide whether it may be interpreted: whether the peak lies inside the measured band, the relative error of $\tau$, and a Boolean \texttt{tau\_is\_identifiable} that is true only when the peak is in band and the relative error is at most 50\%. A two-term fit adds the change in BIC and a flag for an ambiguous split between the terms. Warnings are a list in the output rather than log messages, so the model sees them. Invalid inputs raise errors that are returned to the model as tool errors; they are not retried automatically.

\begin{lstlisting}[language=Python,float=!htbp,label=lst:schema,caption={Part of the output contract of the $\sigq$ spectrum fit (abridged from \texttt{Characterization-tool/src/schema.py}). The flags that govern interpretation are fields of the result, not log messages.}]
class SigmaImagSpectrumFit(BaseModel):
    tau_s: float = Field(description="Relaxation time (s). "
        "Read tau_is_identifiable before using it.")
    tau_s_std: Optional[float]          # None when unsupportable
    peak_in_band: bool                  # False: one flank observed
    relative_tau_error: Optional[float]
    tau_is_identifiable: bool = Field(description="True only when "
        "the peak is in band AND the relative error on tau is at "
        "most 50%. When False, tau ... must not be used to "
        "constrain chemistry.")
    n_terms: int                        # 2 when BIC prefers it by > 10
    main_term_ambiguous: bool
    delta_bic_two_terms: Optional[float]
    warnings: List[str]
\end{lstlisting}

The agent is the prebuilt LangGraph ReAct agent (LangGraph~0.3.21) with the tools loaded from the three MCP services through the LangChain MCP adapters (0.1.7). All 54 tools are bound to the model at once; with this number of tools no retrieval over tool descriptions was needed. The model is Claude Sonnet~5.5 (Bedrock inference profile \texttt{us.anthropic.claude-sonnet-5-5}) with at most 16{,}000 output tokens per call and the provider's default sampling, since the model rejects a temperature setting. A turn may take at most 150 graph steps. The conversation sent to the model keeps the last six user turns with their tool calls, and drops the reasoning blocks of earlier turns. The code sandbox is called with a single attempt and a fixed timeout, because automatic retries against a stalled session multiplied the wait without recovering it.

Each service runs as a container on Amazon ECS (Fargate) behind an internal load balancer: the agent and the frontend with 1~vCPU and 2~GB, the tool services with 2~vCPU and 4~GB, each scaling between one task and two to four tasks on load. Because tools are stateless and read from the store, services scale independently of the agent. The deployment serves a small research group; it has not been load-tested, and the latency reported in Section~\ref{sec:discussion} is dominated by model calls rather than by tool computation.

The system runs inside a single project account. The load balancer is not internet-facing: the frontend is reachable only from the institutional network, and the application itself has no user authentication or per-user data separation, which a multi-group deployment would need. Each service has its own IAM role, limited to the buckets, indices and model it uses. Model-written code runs in the managed AgentCore code interpreter, in a session separate from the services, and sees only the tool outputs passed to it. Model calls stay within the Bedrock region, and traces, prompts and answers are stored in the self-hosted Langfuse stack rather than with a third party. Retrieved literature enters the model's context as text, so instructions embedded in a document could influence an answer; the system has no specific defence against this, and the risk has not been tested.

The results in this paper were produced with the code at the repository listed under Code and data availability, including the infrastructure code for both stacks. The versions that matter for reproduction are the model identifier above, LangGraph~0.3.21, Langfuse~3.224.4 with ClickHouse~24.12, and the PHREEQC thermodynamic database shipped with the modeling service (a corrected \texttt{wateq4f}). The tool services and their tests run locally without AWS; only the ingest, the store, the sandbox and the model require the cloud account. Model behaviour is not deterministic, and the deployed model will change over time; the tool outputs, by contrast, are reproducible from the inputs.

\section{Verification}
\label{sec:verification}

The five code bases---characterization, modeling, literature, ETL and the agent---carry 583 test functions (121, 295, 5, 44 and 118). Tests assert values, not only that a result exists, and include missing columns, invalid inputs and inputs that must be refused. LLM responses are mocked in unit tests.

A test that passes against both the correct code and a defective version proves nothing. A mutation script reintroduces 131 defects, each removing one guardrail or reverting one fix (for example dropping a QC flag, re-enabling a silent default, or swapping a geometric factor for its reciprocal), runs the test file that should notice, requires a failure, and restores the source byte for byte.

A synthetic column with four scenarios---fluid change only, surface change only, both, and neither---checks that the interpretation sequence returns the right verdict in each. Two defects in the attribution logic were found only this way: each produced plausible but wrong verdicts on realistic data, which no review of the answers would have caught. The scenarios, the expected verdicts and the agent's answers are in the code repository (\texttt{report/synthetic}; see Code and data availability).

Using the Langfuse traces, real conversations are replayed against the deployment and scored on structured content: which tools were called, with which inputs, and what they returned. A probe exercises each deployed tool.

A change to retrieval or modeling is accepted only if it improves a held-out evaluation---retrieval evaluation set, SIP fitting benchmark, PHREEQC benchmark and workflow regression---not because one live answer looks better.

\section{Case study: comparison with an independent published model}
\label{sec:case}

\subsection{Experiment and data}

\begin{figure}[!htbp]
\centering
\includegraphics[width=\textwidth]{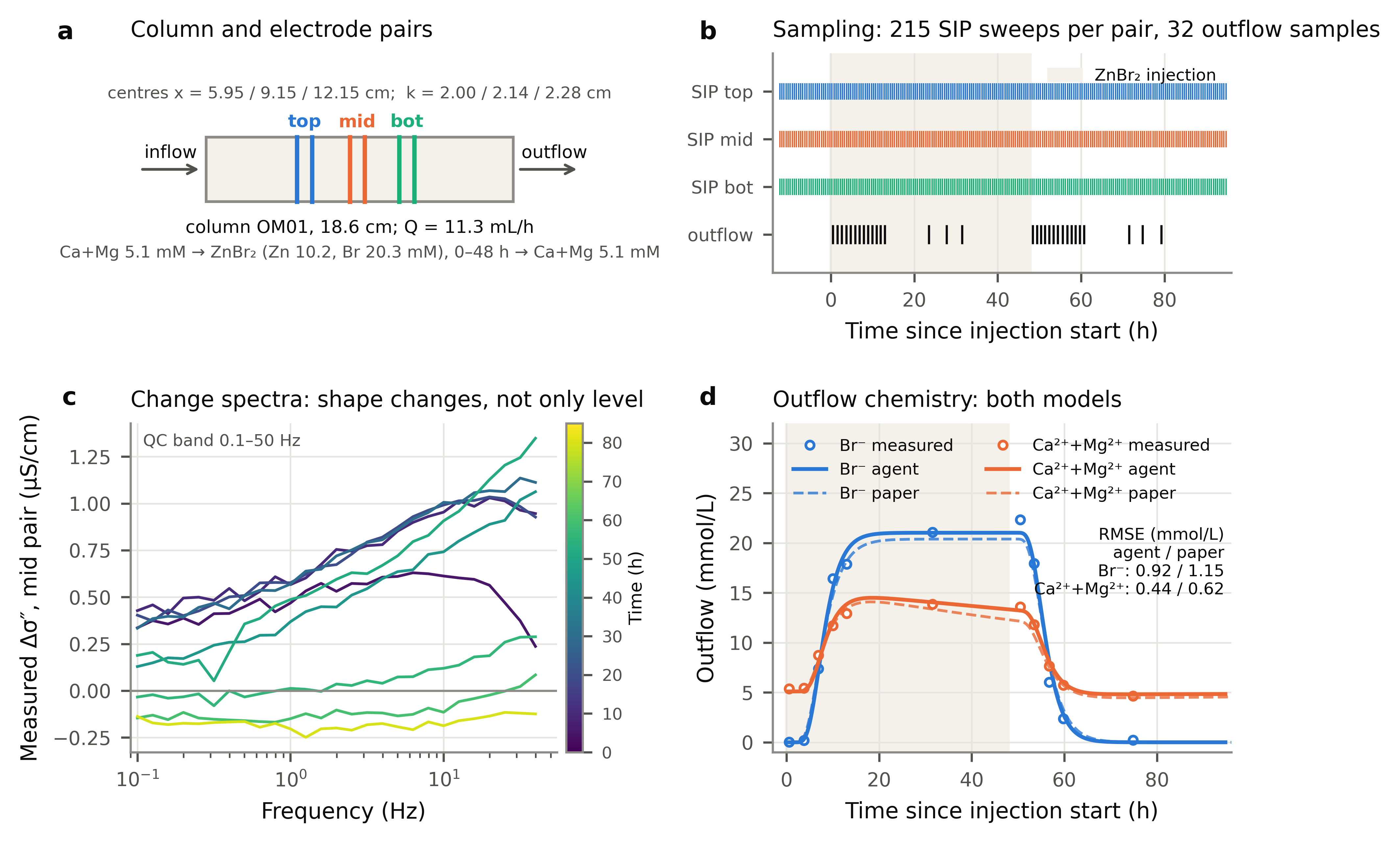}
\caption{Case study, experiment and data. (a) Column OM01 and the electrode pairs. (b) Measurement timeline. (c) Measured change spectra of the mid pair at nine times within the QC band, coloured by time. (d) Outflow chemistry against the agent's and the paper's transport models, with RMSE.}
\label{fig:setup}
\end{figure}

We use the ZnBr$_2$ experiment on column OM01 of Strobel et al.~\citep{strobel2025} (data and code: Zenodo, MIT license~\citep{strobel2024data}). A Ca/Mg background solution (5.1~mM) was displaced by ZnBr$_2$ (Zn 10.2~mM, Br 20.3~mM) for 48~h and then flushed with background solution, at 11.3~mL\,h$^{-1}$ through an 18.6~cm column (Fig.~\ref{fig:setup}a). SIP was measured at three electrode pairs (top, mid, bottom) in 215 sweeps per pair at 41 frequencies between 0.1 and 1000~Hz, and 32 outflow samples were analysed (b). The measured change spectra change in shape, not only in level (c).

The data were converted to the system's standard format with no special adapter: pairs split from the raw export, the instrument clock corrected from the filenames, geometric factors taken from the archive, and a SHA-256 hash of each raw file recorded. Two checks confirmed the conversion: $\dsigq$ at 1~Hz reproduces the series in the paper's code with slope 1.000, and the outflow concentrations match the archive to a median relative difference of about $10^{-10}$.

\subsection{The two models}

Table~\ref{tab:models} compares the models.

The published model~\citep{strobel2025} is a Bayesian reactive-transport model with cation exchange, coupled to SIP at 1~Hz by $\dsigq = a\,c_\mathrm{tracer} + p\,s_\mathrm{Zn}$, with $c_\mathrm{tracer}$ the tracer concentration and $s_\mathrm{Zn}$ the sorbed Zn. We use the posterior median as published. Being calibrated at one frequency, it predicts the same change at every frequency. We did not use the paper's model code; its published outputs serve only as the independent reference.

The agent's model is built from the deployed modeling tools. Transport is one-dimensional advection--dispersion with exchange of Me (Ca+Mg) and Zn and a Zn precipitation term, fitted jointly to outflow chemistry and SIP. The electrical model is the pore-scale SIP model of Section~\ref{sec:system}: a lognormal distribution of pore radii, each pore a Debye relaxation with $\tau = r^2/(2D)$ and $D = 1.3\times10^{-9}$~m$^2$\,s$^{-1}$, with amplitude $\propto 3\Sigma_s/(\sigma_w r)$ (so the spectrum weights pores by $1/r$), calibrated on each pair's pre-injection spectrum. During the experiment, surface conductance $\Sigma_s$ scales with ionic strength as $I^{b}$ and with the Zn share of the exchange sites through a factor $(1+\kappa\,\theta_\mathrm{Zn})$; relaxation times shorten with pore-water salinity (one exponent $q$ per pair) and with Zn on the sites (exponent $\lambda$), and follow the fluid with a fitted lag. Effluent conductivity is converted to ionic strength with PHREEQC and a meter factor of 1.357, obtained from four pre-injection samples and checked against the full ion analyses.

\begin{table}[!htbp]
\centering
\small
\caption{The two models compared.}
\label{tab:models}
\begin{tabularx}{\textwidth}{@{}lXX@{}}
\toprule
 & Published model~\citep{strobel2025} & Agent's model \\
\midrule
Transport & Reactive transport with cation exchange, Bayesian & Advection--dispersion with Me/Zn exchange and Zn precipitation, least squares \\
SIP coupling & $\dsigq = a\,c_\mathrm{tracer} + p\,s_\mathrm{Zn}$ & Debye relaxations over a pore-radius distribution; $\Sigma_s(I,\theta_\mathrm{Zn})$, $\tau(I,\theta_\mathrm{Zn})$ with lag \\
Frequencies & 1~Hz (frequency-independent) & Full spectrum; 6 frequencies fitted \\
Calibration data & Outflow and SIP of all three salts & Outflow and SIP of ZnBr$_2$; pre-injection spectra \\
Electrical parameters & $a$, $p$ & $\kappa$, $b$ and $q$ per pair, $\lambda$, lag; reference spectrum per pair \\
\bottomrule
\end{tabularx}
\end{table}

\subsection{Protocol}

The agent was given the experimental conditions and the measured column properties, never the paper's posterior or parameter values. The joint fit used six frequencies (0.1, 0.316, 1, 3.16, 10 and 31.6~Hz) of all three pairs and the ZnBr$_2$ outflow chemistry. Three kinds of data were held out: the remaining frequencies up to 50~Hz (5~Hz for the bottom pair); the flush window from 48 to 62~h, through a separate fit that excluded it; and the NaBr and CaBr$_2$ experiments on the same column, which were predicted with the column parameters from the ZnBr$_2$ fit, refitting only the species-specific exchange constants.
Frequencies above 50~Hz (top, mid) and above 5~Hz (bottom), where the spectra fail the quality checks, are logged as QC exclusions for all models. The change $\dsigq$ is taken relative to the mean of the pre-injection sweeps. The paper's choice of 1~Hz was inferred from its data and code. Two starting points reach the same optimum.

\subsection{Results}

\begin{figure}[!htbp]
\centering
\includegraphics[width=\textwidth]{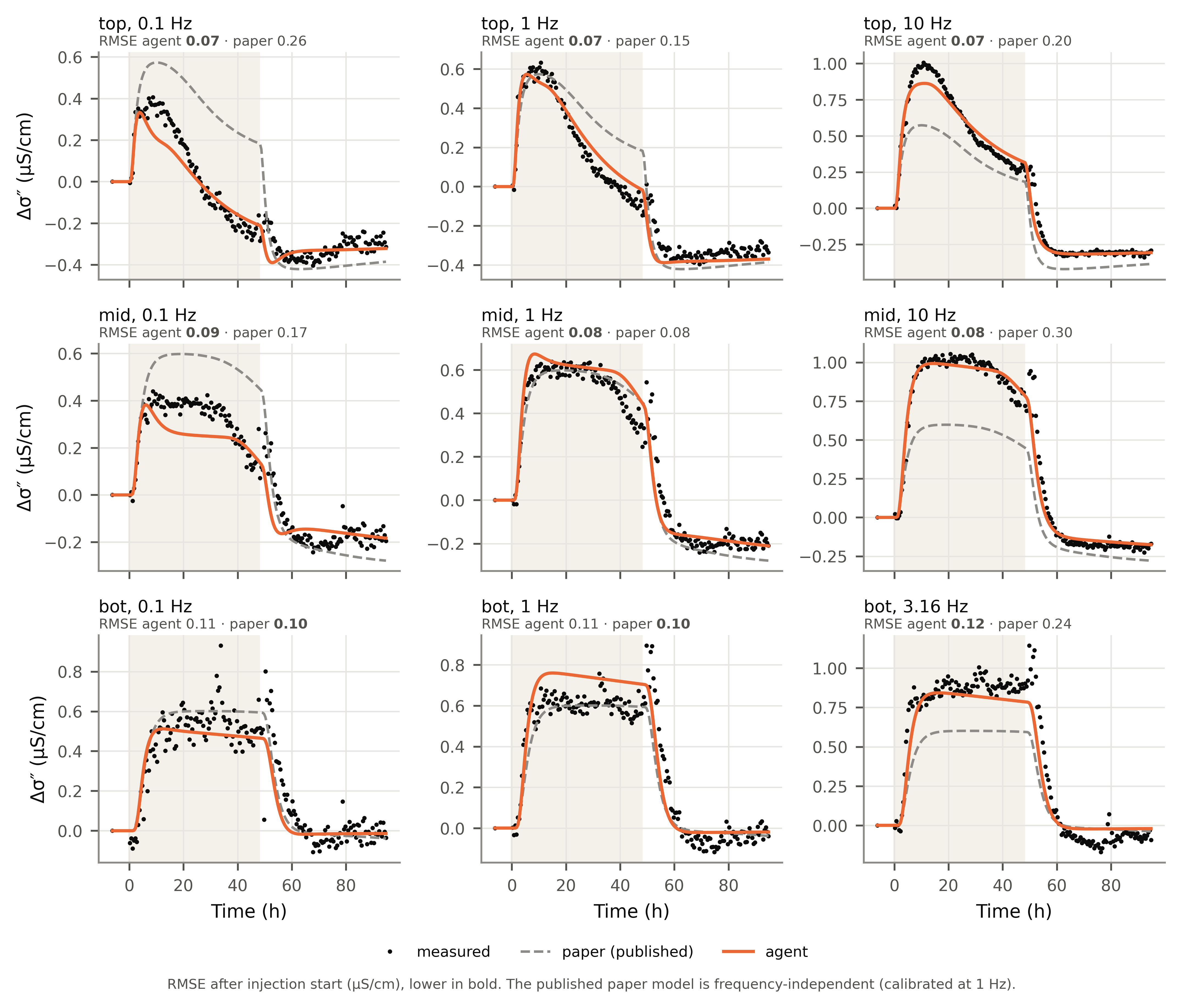}
\caption{Case study, $\dsigq$ through time at three frequencies for each pair (bottom pair 3.16~Hz instead of 10~Hz; its QC limit is 5~Hz). Measured (points), agent's model (orange) and the published model (grey dashed). RMSE after injection start in $\mu$S\,cm$^{-1}$, lower in bold. The published model is frequency-independent, calibrated at 1~Hz.}
\label{fig:time}
\end{figure}

Figure~\ref{fig:time} shows $\dsigq$ at three frequencies for each pair. The agent's model follows the rise at the Zn front, the plateau, and the drop at the flush; its RMSE is lower than or equal to the published model's in 7 of 9 panels. The published model is close at 1~Hz, where it was calibrated, and for the bottom pair at 0.1 and 1~Hz, where it is lower by 0.01~$\mu$S\,cm$^{-1}$. Away from 1~Hz its frequency-independent prediction overshoots at 0.1~Hz and undershoots at 10~Hz.

\begin{figure}[!htbp]
\centering
\includegraphics[width=\textwidth]{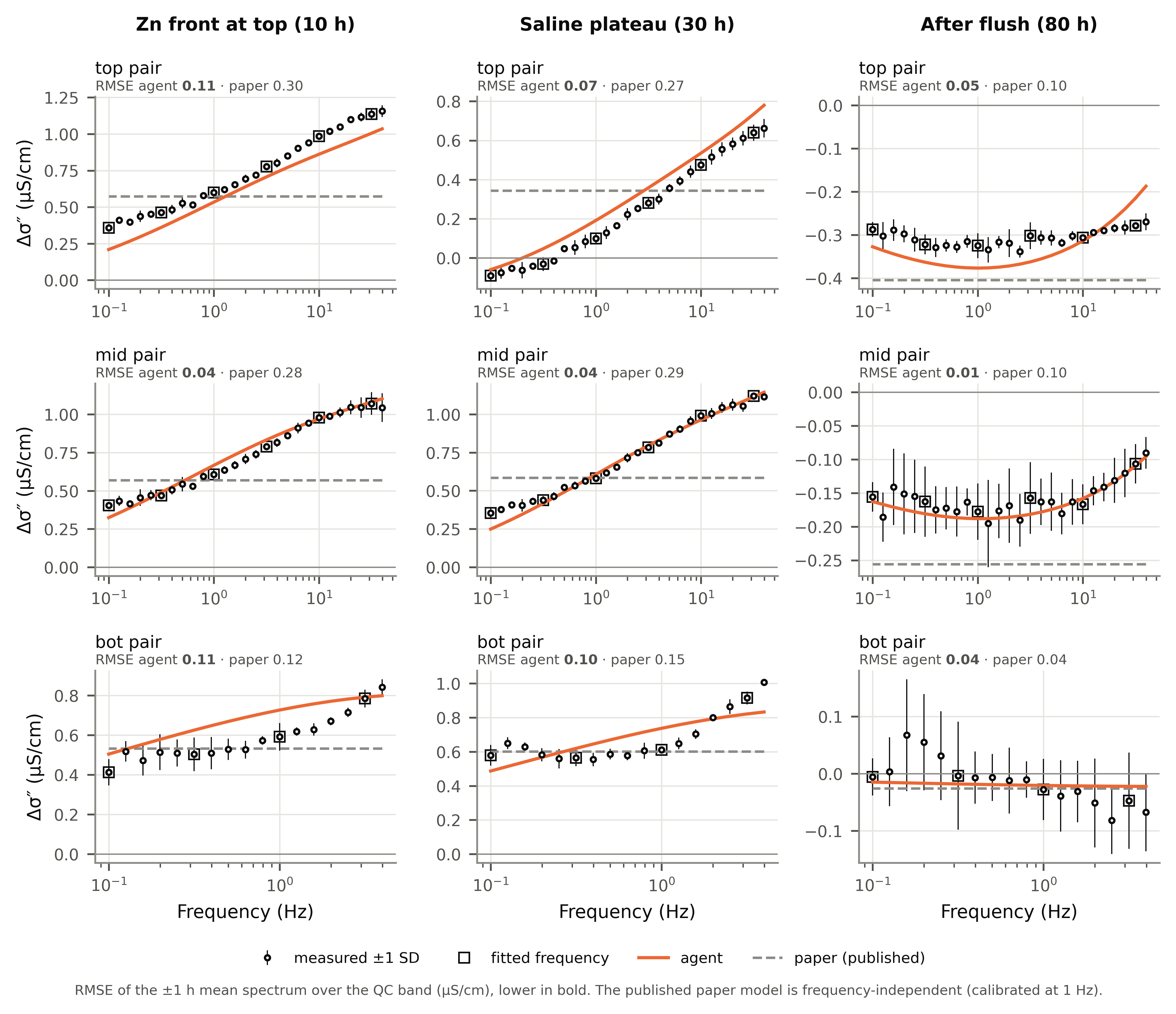}
\caption{Case study, change spectra at the Zn front (10~h), the plateau (30~h) and after the flush (80~h) for each pair: measured $\pm1$~SD over $\pm1$~h, fitted frequencies boxed, agent's model and published model. RMSE of the mean spectrum over the QC band, lower in bold.}
\label{fig:spectra}
\end{figure}

Figure~\ref{fig:spectra} shows the change spectra at the Zn front (10~h), on the plateau (30~h) and after the flush (80~h). The measured change rises with frequency during injection and turns negative after the flush. The agent's model reproduces this shape; the published model, by construction, predicts a flat line. The agent's RMSE is lower or equal in all nine panels (the bottom pair at 80~h ties at 0.04~$\mu$S\,cm$^{-1}$).

\begin{figure}[!htbp]
\centering
\includegraphics[width=\textwidth]{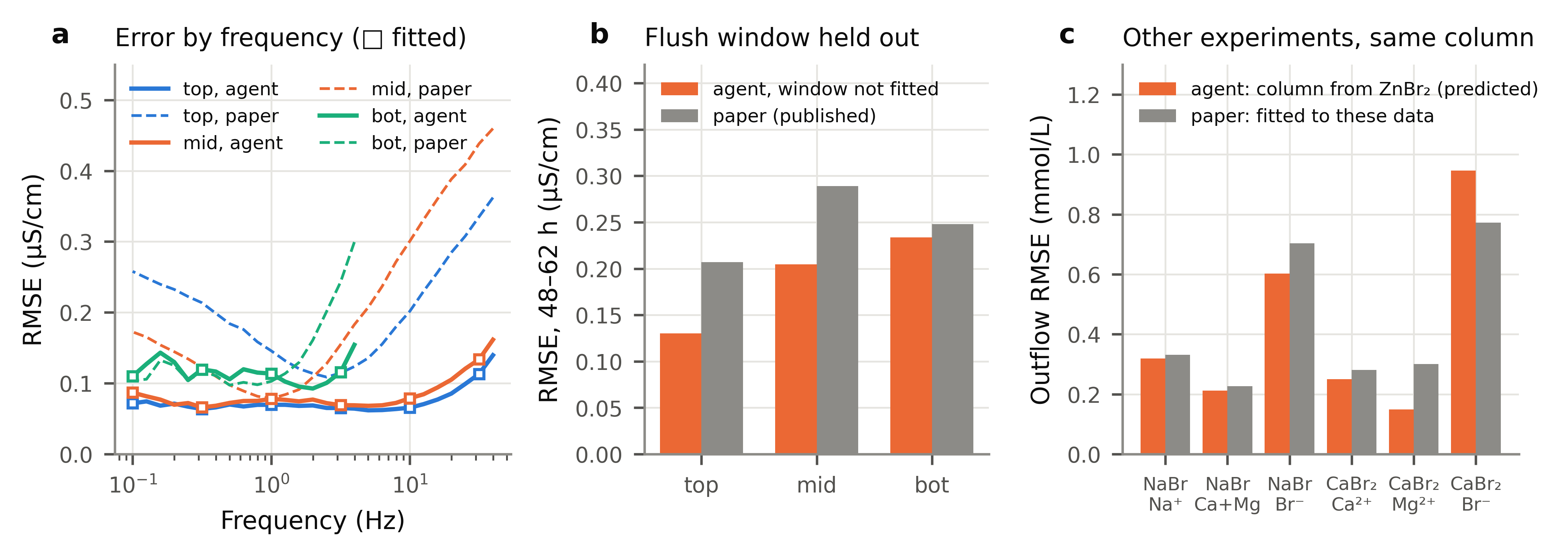}
\caption{Case study, held-out evaluation. (a) RMSE against frequency for the agent's model and the published model; boxes mark the fitted frequencies. (b) The flush window 48--62~h: the agent's model fitted without it, the published model fitted on all times. (c) The other experiments on the same column: the agent predicts NaBr and CaBr$_2$ outflow from the ZnBr$_2$ column parameters, while the published model was fitted to those data.}
\label{fig:eval}
\end{figure}

Table~\ref{tab:results} summarizes the comparison and Fig.~\ref{fig:eval} the held-out tests. Over the QC band the agent's RMSE is 0.076, 0.086 and 0.117~$\mu$S\,cm$^{-1}$ for top, mid and bottom against 0.213, 0.236 and 0.149 for the published model. On the frequencies not used in the fit the agent's RMSE is the same to within 0.001, so the fit does not rely on the fitted frequencies (Fig.~\ref{fig:eval}a). In the flush window, which the agent's held-out fit never saw, its RMSE is 0.130, 0.205 and 0.234 against 0.207, 0.289 and 0.248 for the published model, which was fitted on all times (b). For the outflow of the ZnBr$_2$ experiment the agent's transport model has RMSE 0.92~mmol\,L$^{-1}$ for Br$^-$ and 0.44 for Ca$^{2+}$+Mg$^{2+}$, against 1.15 and 0.62 for the published model (Fig.~\ref{fig:setup}d). Predicting the NaBr and CaBr$_2$ experiments from the ZnBr$_2$ column parameters, the agent's errors are lower than those of the published model, which was fitted to those data, for five of six ions; the exception is Br$^-$ in CaBr$_2$ (0.95 against 0.77~mmol\,L$^{-1}$) (c).

\begin{table}[!htbp]
\centering
\footnotesize
\caption{Final comparison. RMSE of $\dsigq$ in $\mu$S\,cm$^{-1}$ (top / mid / bottom pair) and of outflow concentrations in mmol\,L$^{-1}$. Lower values in bold.}
\label{tab:results}
\begin{tabular}{@{}lll@{}}
\toprule
 & Agent's model & Published model \\
\midrule
$\dsigq$, QC band (0.1--50~Hz; bottom 0.1--5~Hz) & \textbf{0.076 / 0.086 / 0.117} & 0.213 / 0.236 / 0.149 \\
$\dsigq$, held-out frequencies only & \textbf{0.076 / 0.086 / 0.117} & 0.210 / 0.233 / 0.147 \\
$\dsigq$, flush window 48--62~h (agent: held out) & \textbf{0.130 / 0.205 / 0.234} & 0.207 / 0.289 / 0.248 \\
Outflow ZnBr$_2$, Br$^-$ / Ca$^{2+}$+Mg$^{2+}$ & \textbf{0.92 / 0.44} & 1.15 / 0.62 \\
NaBr (agent predicted, paper fitted): Na$^+$ / Ca+Mg / Br$^-$ & \textbf{0.32 / 0.21 / 0.60} & 0.33 / 0.23 / 0.70 \\
CaBr$_2$ (agent predicted, paper fitted): Ca$^{2+}$ / Mg$^{2+}$ / Br$^-$ & \textbf{0.25 / 0.15} / 0.95 & 0.28 / 0.30 / \textbf{0.77} \\
\bottomrule
\end{tabular}
\end{table}

\subsection{Analysis}

In the fitted model the spectral change comes from two effects: salinity shortening the relaxation times and changing surface conductance, and the composition of the exchange sites. Zn on the sites lowers surface conductance ($\kappa = -0.29$) and shortens relaxation times further ($\lambda = -0.40$). Relaxation times follow the fluid with a lag of about 3~h (2.8~h in the fit to all data, 4.5~h with the flush window held out). The salinity exponent of $\tau$ differs between pairs: 1.69 and 1.78 for top and mid, 0.55 for the bottom pair. It is fitted, not predicted, and points to a property of each electrode volume. The calibrated relaxation-time distribution peaks at $10^{-1.2}$~s with half of its $\sigq$ weight inside the measured band (Fig.~\ref{fig:model}i).

Neither model captures the transient at the start of the flush, when $\dsigq$ spikes for a few hours (Fig.~\ref{fig:time}); both have their largest errors there. Neither reproduces the bottom pair's spectral shape, flat between 0.1 and 1~Hz and rising above (Fig.~\ref{fig:spectra}). The calibrated reference spectra themselves leave a structural misfit of 0.08--0.10~$\mu$S\,cm$^{-1}$, three to four times the measurement error: a lognormal pore-size distribution with $\tau = r^2/(2D)$ cannot match the flat low-frequency part of the pre-injection spectra. Two alternatives were tested under the acceptance rule: a Cole--Cole-shaped distribution made the held-out cost worse and was rejected, and fitting the distribution jointly with the transport changed the held-out errors by 2\% or less, so the simpler calibration was kept.

The Zn exchange constant $k_{d,\mathrm{Zn}}$ sits at its bound, and the Me exchange constant is poorly constrained; these parameters should not be interpreted. The exchange-site interpretation is conditional on the transport model.

The comparison does not identify a mineral or a sorption mechanism; SIP alone cannot do that, and no solid-phase data were used. It is one experiment on one column, and the agent's model has more electrical parameters than the published one (Table~\ref{tab:models}). What the held-out tests do support is narrower: a model that uses the full spectrum and an explicit fluid state predicts frequencies, a time window and companion experiments that it was not fitted to, and does so better than a single-frequency linear proxy calibrated on more data. For the question Strobel et al.\ asked, this suggests that SIP does carry information about the exchange-site state, but reading it requires the whole spectrum and a model of the pore fluid.

The case used the modeling service's tool functions, but the joint fits were run as scripts calling those functions, not through conversations with the deployed agent: the column--SIP coupling tools are not yet deployed. Registering them and running the case end to end through the agent is the next step.

\section{Discussion}
\label{sec:discussion}

\subsection{What made the agent trustworthy}

The properties that mattered were structural. Because numbers come only from tools, every number in an answer can be traced and checked, and a wrong number points to a tool, which can be tested and fixed, rather than to the model's text. Because ``undetermined'' is an allowed answer, the agent declined to plot data it did not have and declined to call scatter a change (Section~\ref{sec:system}). Because exclusions are logged, the frequencies that every model in the case study ignores are visible, not hidden in a default. Because guardrails are guarded by mutation tests, removing one breaks the build. And because modeling changes must improve a held-out evaluation, the comparison with the published model could not be won by adding parameters that fit the training data only.

\subsection{Agents as model builders}

The comparison exposed physics the tool library lacked, and the library was extended---the coupling between column transport and SIP spectra, the salinity dependence of relaxation times---under the acceptance rule. That is how a modeler works with a benchmark, and it carries the same risk: overfitting one case. The held-out frequencies, the held-out window and the transfer to two other experiments limit that risk but do not remove it. A second, independent dataset is the real test.

\subsection{Operating an agent in the cloud}

Operating the system taught practical lessons that matter as much as model choice. Idle network connections in the agent backend died silently, so the first call after a quiet period waited for its full timeout; deployments are therefore tested after ten idle minutes, not only when warm. Model end-of-life dates force migrations, and the regression suite is what makes them safe to carry out. Observability needs maintenance of its own: a floating image tag pulled a Langfuse release whose database migration required a newer ClickHouse than the deployed one, which stopped the tracing service until the versions were pinned. Tracing is only useful if it is monitored like any other service. From the Langfuse traces of 73 question turns on Claude Sonnet~5.5 between 5~November and 15~December 2026 (47 conversations, median one question each), a question took a median of 61~s from submission to answer (90th percentile 132~s, maximum 270~s; 92 timed turns) and six model calls. Its median token use was 326{,}000 input and 4{,}500 output tokens, about US\$0.71 at Anthropic's list price of \$2 and \$10 per million input and output tokens (90th percentile \$1.35); a conversation cost a median of \$0.79 (90th percentile \$3.22). Input tokens dominate because the whole tool history is resent on every call and no prompt caching was enabled; caching is the obvious next saving. Bedrock prices may differ from the list price.

\subsection{Limitations}

The validation covers one open case with an independent model, and the coupling physics was developed with that case in view. All three electrode pairs were used in the fit; no pair was held out. The forward models assume one mechanism at a time. The literature corpus is thin for some chemistries; in the case study it contained no paper on ZnBr$_2$ injection. The deployment is an internal development system. LLM outputs are not deterministic; the guardrails constrain which numbers can appear but not how the explanation is worded.

\subsection{Generalization}

The architecture---a frontend, provenance-keeping ingest, a curated store, an agent restricted to explanation, and typed tool services with contracts and mutation-guarded tests---does not depend on SIP. It transfers to other laboratory geophysical methods such as electrical resistivity, nuclear magnetic resonance and seismic measurements. The physics tools do not transfer; each method needs its own, and each needs to be validated against data in the same way.

\section{Conclusions}
\label{sec:conclusions}

We built and deployed a cloud agent for SIP laboratory data in which the language model explains and tools compute, and we validated it as a model rather than as a chatbot. Its tool library, used under a held-out acceptance rule, produced a model of an open ZnBr$_2$ column experiment that reproduces the measured change spectra over 0.1--50~Hz with about half to one third of the error of the published single-frequency model, on frequencies, a time window and companion experiments it was not fitted to. The agent's value lies less in any single answer than in the record behind it: which tool produced each number, which data were excluded and why, and where the answer is undetermined. Scientific agents should be held to the standard of scientific models---measured data, an independent reference, and held-out evidence.

\section*{Code and data availability}
The SIP and geochemical data and the published model outputs are from Strobel et al.~\citep{strobel2024data} (Zenodo, MIT license). The system code---frontend, ingest, agent, the three tool services, the infrastructure code for the deployment and for the Langfuse stack---together with the converted case data, the validation scripts and fit results, the figure scripts and the sources of this paper are at \url{https://github.com/ChaoZeng-pnnl/Geophysics-Agent}.

\section*{Acknowledgements}
We thank C.~Strobel, A.~St\"oriko, O.~A.~Cirpka and A.~Mellage for publishing their data, code and posterior samples openly.

\bibliographystyle{unsrtnat}
\bibliography{refs}

\end{document}